\documentclass[letterpaper,11pt]{article}

\usepackage[T1]{fontenc}
\usepackage{amsmath,amssymb,amsthm}
\usepackage[margin=1in]{geometry}
\usepackage{microtype}
\usepackage{tikz}
\usepackage{caption}
\usepackage{enumitem}
\usepackage[colorlinks=true,linkcolor=blue,citecolor=blue,urlcolor=blue]{hyperref}
\usepackage{orcidlink}
\usepackage{todonotes}

\newtheorem{theorem}{Theorem}
\newtheorem{lemma}[theorem]{Lemma}
\newtheorem{corollary}[theorem]{Corollary}
\newtheorem{proposition}[theorem]{Proposition}
\newtheorem{reductionrule}{Reduction Rule}
\newcommand{\DFEE}{\textnormal{\textsc{Diamond-Free Edge Editing}}}
\newcommand{\Klarge}{\mathcal{K}_{\mathrm{I}}^{\mathrm{large}}}
\newcommand{\Ksmall}{\mathcal{K}_{\mathrm{I}}^{\mathrm{small}}}
\newcommand{\Ktwo}{\mathcal{K}_{\mathrm{II}}}

\title{An Improved Kernel for Diamond-Free Edge Editing}
\author{%
  Kangyi Tian\,\orcidlink{0009-0004-1756-8804}
  \qquad
  Mingyu Xiao\thanks{Corresponding author.}\hspace{0.5em}\orcidlink{0000-0002-1012-2373}\\[0.4em]
  \normalsize University of Electronic Science and Technology of China, Chengdu, China\\
  \small\href{mailto:kangyitian947@gmail.com}{\texttt{kangyitian947@gmail.com}}
  \quad
  \href{mailto:myxiao@uestc.edu.cn}{\texttt{myxiao@uestc.edu.cn}}%
}
\hypersetup{pdfauthor={Kangyi Tian and Mingyu Xiao}}
\date{}

\begin{document}
\maketitle
\begin{abstract}
Edge modification problems defined by forbidden induced
subgraphs have been extensively studied in parameterized
algorithms and kernelization, particularly for connected
forbidden graphs on four vertices. We study \DFEE{}, where
a diamond is the graph obtained from $K_4$ by removing one edge.
Given a graph $G$ and an integer $k$, the problem asks whether
$G$ can be made diamond-free using at most $k$ edge additions
and deletions in total. We give a polynomial-time kernel with
$O(k^6)$ vertices, improving the $O(k^8)$-vertex kernel of
Cao, Rai, Sandeep, and Ye (\emph{Algorithmica}, 2022).
The improvement comes from two refinements.
We first show that every yes-instance has a minimum solution
whose additions lie in a set of $O(k^5)$ nonedges.
We then bound the number of additional vertices charged to each
pair by $O(k)$, yielding an $O(k^6)$-vertex kernel.

\end{abstract}
\section{Introduction}\label{sec:introduction}
Graph-based clustering represents data items by vertices and similarities between them by edges.
Such models have been used, for
example, to cluster gene expression patterns in
bioinformatics~\cite{BenDorSY99} and to cluster documents 
from training data~\cite{BansalBC04}.
A standard approach seeks a
\emph{cluster graph}, that is, a vertex-disjoint union of cliques.
The corresponding \textsc{Cluster
Editing} problem asks for a minimum number of edge additions
and deletions that transform the input graph into a cluster
graph~\cite{ShamirST04}. The problem has been extensively
studied through approximation
algorithms~\cite{BansalBC04,CharikarGW05}, randomized
approximation algorithms~\cite{AilonCN08}, and parameterized
algorithms and kernelization~\cite{GrammGGHN05,ChenMeng12,CaoChen12}.
Each clique represents a cluster, so every data item belongs to
exactly one cluster. This requirement can be too restrictive
when the data have overlapping clusters.

To allow overlaps, Fellows et al.~\cite{FGKNU11} introduced
models in which clusters are maximal cliques and the number of
maximal cliques containing a vertex or an edge is bounded.
In particular, a graph has the \emph{1-edge-overlap property}
if each edge belongs to at most one maximal clique.
Equivalently, any two maximal cliques share at most one vertex.
This permits a vertex to belong to several clusters while
limiting the intersection of any two clusters. Fellows et
al.\ showed that these graphs are exactly the diamond-free graphs.
A \emph{diamond} is $K_4$ with one edge removed, and a graph is
\emph{diamond-free} if it contains no induced diamond.
We study the \DFEE{} problem: given a graph $G$ and a nonnegative integer
$k$, can adding and deleting at most $k$ edges in total make
$G$ diamond-free? Thus the problem asks for a bounded number
of edge modifications to obtain a graph with the
1-edge-overlap property.

The problem belongs to the general study of $H$-free graph
modification. For a fixed graph $H$, a graph is $H$-free if it
contains no induced copy of $H$. The edge deletion variant
permits only edge deletions, the edge completion variant
permits only edge additions, and the edge editing variant
permits both. More generally, the target class may be
specified by a family $\mathcal H$ of forbidden induced
subgraphs. Aravind, Sandeep, and
Sivadasan~\cite{AravindSS17} proved that $H$-free edge editing
is NP-complete for every fixed $H$ with at least three vertices.
On the other hand, Cai~\cite{Cai96} showed that, for every
fixed finite family $\mathcal H$, these modification problems
are fixed-parameter tractable with respect to the number $k$
of modifications: they can be solved in time $f(k)n^{O(1)}$,
where $n$ is the number of input vertices. We refer to the
survey of Crespelle et al.~\cite{CDFG23} for a broader account
of parameterized algorithms for edge modification problems.

Kernelization asks whether polynomial-time preprocessing can
reduce an instance to an equivalent instance whose size is
bounded by a function of $k$. A kernel is polynomial if this
bound is polynomial in $k$. For vertex deletion to a class
specified by a fixed finite family $\mathcal H$, a solution
must hit every forbidden induced subgraph of the input.
This gives a hitting-set formulation with sets of bounded size
and leads to polynomial kernels using kernelization for
\textsc{$d$-Hitting Set}~\cite{AbuKhzam10}.
The same approach does not directly apply to edge modification,
because an edge modification can create new forbidden induced
subgraphs. For example, deleting an edge of a $K_4$ creates a
diamond. Consequently, eliminating the diamonds present in the
input does not suffice: vertices outside those diamonds may
still constrain later edits.

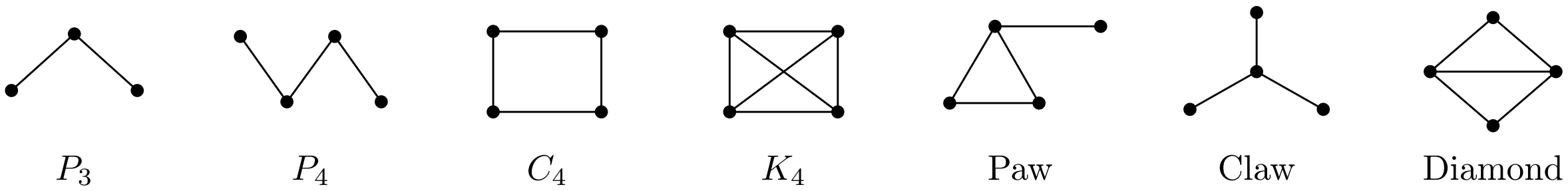
\begin{figure}[htbp]
\centering
\begingroup
\begin{tikzpicture}[
  x=1.25cm,y=1.25cm,
  font=\small,
  every node/.style={inner sep=0pt,outer sep=0pt},
  kv/.style={circle,fill=.,minimum size=3.7pt},
  ke/.style={line width=.55pt,draw=.},
  glabel/.style={anchor=base,font=\small}
]
  \begin{scope}
    \draw[ke] (-.5,-.15) -- (0,.30) -- (.5,-.15);
    \foreach \p in {(-.5,-.15),(0,.30),(.5,-.15)} \node[kv] at \p {};
    \node[glabel] at (0,-.86) {$P_3$};
  \end{scope}
  \begin{scope}[xshift=2.35cm]
    \draw[ke] (-.56,.28) -- (-.19,-.24) -- (.19,.28) -- (.56,-.24);
    \foreach \p in {(-.56,.28),(-.19,-.24),(.19,.28),(.56,-.24)} \node[kv] at \p {};
    \node[glabel] at (0,-.86) {$P_4$};
  \end{scope}
  \begin{scope}[xshift=4.70cm]
    \draw[ke] (-.43,-.32) -- (.43,-.32) -- (.43,.32) -- (-.43,.32) -- cycle;
    \foreach \p in {(-.43,-.32),(.43,-.32),(.43,.32),(-.43,.32)} \node[kv] at \p {};
    \node[glabel] at (0,-.86) {$C_4$};
  \end{scope}
  \begin{scope}[xshift=7.05cm]
    \draw[ke] (-.43,-.32) -- (.43,-.32) -- (.43,.32) -- (-.43,.32) -- cycle;
    \draw[ke] (-.43,-.32) -- (.43,.32) (-.43,.32) -- (.43,-.32);
    \foreach \p in {(-.43,-.32),(.43,-.32),(.43,.32),(-.43,.32)} \node[kv] at \p {};
    \node[glabel] at (0,-.86) {$K_4$};
  \end{scope}
  \begin{scope}[xshift=9.40cm]
    \draw[ke] (-.56,-.25) -- (.15,-.25) -- (-.20,.36) -- cycle;
    \draw[ke] (-.20,.36) -- (.64,.36);
    \foreach \p in {(-.56,-.25),(.15,-.25),(-.20,.36),(.64,.36)} \node[kv] at \p {};
    \node[glabel] at (0,-.86) {Paw};
  \end{scope}
  \begin{scope}[xshift=11.75cm]
    \draw[ke] (0,0) -- (-.53,-.30) (0,0) -- (.53,-.30) (0,0) -- (0,.47);
    \foreach \p in {(0,0),(-.53,-.30),(.53,-.30),(0,.47)} \node[kv] at \p {};
    \node[glabel] at (0,-.86) {Claw};
  \end{scope}
  \begin{scope}[xshift=14.10cm]
    \draw[ke] (0,.43) -- (.50,0) -- (0,-.43) -- (-.50,0) -- cycle;
    \draw[ke] (-.50,0) -- (.50,0);
    \foreach \p in {(0,.43),(.50,0),(0,-.43),(-.50,0)} \node[kv] at \p {};
    \node[glabel] at (0,-.86) {Diamond};
  \end{scope}
\end{tikzpicture}
\endgroup
\caption{Forbidden induced graphs in Table 1.}
\label{fig:kernel-overview}
\end{figure}

Polynomial kernels are known for several important target
classes. \textsc{Cluster Editing}, which is the $P_3$-free
case, admits a kernel with at most $2k$
vertices~\cite{ChenMeng12,CaoChen12}. For cographs, that is, $P_4$-free
graphs, Guillemot et al.~\cite{GuillemotHPP13} gave
$O(k^3)$-vertex kernels for edge deletion, completion, and
editing. However, polynomial kernels do not follow from
fixed-parameter tractability even when a single graph is
forbidden. Kratsch and Wahlstr\"om~\cite{KratschW13}
constructed a seven-vertex graph $H$ for which $H$-free edge
deletion and editing admit no polynomial kernels unless
$\mathrm{NP}\subseteq\mathrm{coNP}/\mathrm{poly}$.
Cai and Cai~\cite{CaiCai15} established further lower bounds;
in particular, the same conclusion holds for every noncomplete
3-connected graph $H$.
Even when $|V(H)|=4$, the existence
of a polynomial kernel for \textsc{Claw-Free Edge Deletion}
remains a longstanding open problem~\cite{CDFG23,YuanZ26}.
For classes that admit polynomial kernels, improving the kernel
size requires more precise bounds on the vertices that must
be retained.
Table~\ref{tab:kernel-overview} summarizes these bounds,
and Figure~\ref{fig:kernel-overview} shows the corresponding forbidden graphs.

\begin{table}[htbp]
\centering
\caption{Kernel vertex bounds for $H$-free edge modification.
P means polynomial-time solvable; Open means polynomial
kernelization is unresolved. No poly means no polynomial
kernel unless $\mathrm{NP}\subseteq\mathrm{coNP}/\mathrm{poly}$.
}
\label{tab:kernel-overview}
\begingroup
\begin{tikzpicture}[
  x=.0895\linewidth,y=.85cm,
  font=\small,
  every node/.style={inner sep=0pt,outer sep=0pt},
  cell/.style={anchor=center},
  name/.style={anchor=west}
]
  \fill[gray!9] (0,-4.56) rectangle (11.15,-5.38);
  \draw[draw=.,line width=.65pt] (0,.32) -- (11.15,.32);
  \node[name,font=\bfseries] at (.15,0) {Graph $H$};
  \node[cell,font=\bfseries] at (3.05,0) {Deletion};
  \node[cell,font=\bfseries] at (5.85,0) {Completion};
  \node[cell,font=\bfseries] at (8.85,0) {Editing};
  \draw[draw=.,line width=.4pt] (0,-.32) -- (11.15,-.32);
  \foreach \yy in {-1.14,-1.82,-2.50,-3.18,-3.86,-4.56}
    \draw[gray!35,line width=.2pt] (0,\yy) -- (11.15,\yy);

  \node[name] at (.15,-.76) {$P_3$};
  \node[cell] at (3.05,-.76) {$2k$~\cite{CaoKe21}};
  \node[cell] at (5.85,-.76) {P};
  \node[cell] at (8.85,-.76) {$2k$~\cite{ChenMeng12}};

  \node[name] at (.15,-1.48) {$P_4$};
  \node[cell] at (3.05,-1.48) {$O(k^3)$~\cite{GuillemotHPP13}};
  \node[cell] at (5.85,-1.48) {$O(k^3)$~\cite{GuillemotHPP13}};
  \node[cell] at (8.85,-1.48) {$O(k^2\log k)$~\cite{CrespellePT24}};

  \node[name] at (.15,-2.16) {$C_4$};
  \node[cell] at (3.05,-2.16) {No poly~\cite{CaiCai15}};
  \node[cell] at (5.85,-2.16) {No poly~\cite{CaiCai15}};
  \node[cell] at (8.85,-2.16) {No poly~\cite{CaiCai15}};

  \node[name] at (.15,-2.84) {$K_4$};
  \node[cell] at (3.05,-2.84) {$O(k^3)$~\cite{Tsur21}};
  \node[cell] at (5.85,-2.84) {P};
  \node[cell] at (8.85,-2.84) {$O(k^3)$~\cite{Tsur21}};

  \node[name] at (.15,-3.52) {Paw};
  \node[cell] at (3.05,-3.52) {$O(k^4)$~\cite{YuanKC21}};
  \node[cell] at (5.85,-3.52) {$O(k)$~\cite{YuanKC21}};
  \node[cell] at (8.85,-3.52) {$O(k^6)$~\cite{EibenLS20}};

  \node[name] at (.15,-4.20) {Claw};
  \node[cell] at (3.05,-4.20) {Open~\cite{CDFG23}};
  \node[cell] at (5.85,-4.20) {Open~\cite{CDFG23}};
  \node[cell] at (8.85,-4.20) {Open~\cite{CDFG23}};

  \node[name,font=\footnotesize\bfseries] at (.15,-4.97) {Diamond};
  \node[cell] at (3.05,-4.97) {$O(k^2)$~\cite{TianPX25}};
  \node[cell] at (5.85,-4.97) {P};
  \node[cell] at (8.85,-4.97)
    {$O(k^8)$~\cite{CaoRSY22}\,$\longrightarrow$\,$\boldsymbol{O(k^6)}$ [This paper]};
  \draw[draw=.,line width=.65pt] (0,-5.38) -- (11.15,-5.38);

\end{tikzpicture}
\endgroup
\end{table}

For the diamond-free graphs, Fellows et
al.~\cite{FGKNU11} proved that edge deletion and editing are
NP-complete and gave an $O(k^4)$-vertex kernel for edge
deletion. 
Sandeep and Sivadasan~\cite{SS15} improved the
 bound for edge deletion to $O(k^3)$. 
Cao, Rai, Sandeep, and
Ye~\cite{CaoRSY22} subsequently gave another cubic-vertex
kernel for edge deletion and an $O(k^8)$-vertex kernel for edge editing.
Recently, Tian, Pan, and Xiao~\cite{TianPX25} improved
the kernel for edge deletion to $O(k^2)$ vertices.

\par\medskip\noindent\begin{minipage}{\linewidth}
\paragraph{Our Contribution.}
We give a polynomial-time kernelization algorithm for \DFEE{} whose output has $O(k^6)$ vertices, improving the $O(k^8)$-vertex bound of Cao et al.~\cite{CaoRSY22}.
In our kernel, the parameter $k$ will not increase.

\begin{theorem}\label{thm:main}
\DFEE{} admits a polynomial-time kernel with $O(k^6)$ vertices.
\end{theorem}
\end{minipage}\par\medskip

We use the preprocessing of Cao et al.~\cite{CaoRSY22}.
A maximal clique is of type~I if it shares an edge with another
maximal clique, and of type~II otherwise. After preprocessing,
the number of vertices belonging to type-I cliques can be bounded by $O(k^5)$.
Moreover, the union $S$ of the small type-I cliques has
$O(k^3)$ vertices, and every addition in a minimum solution
of a yes-instance has both endpoints in $S$.
It remains to bound the retained vertices belonging to no
type-I clique.
The previous kernel marked $O(k^2)$ vertices per pair in
$S$ and retained all marked vertices. The $O(k^6)$ pairs
therefore gave the $O(k^8)$ bound.
We improve this bound in two ways.
First, we reduce the number of pairs that contribute additional
marked vertices to $O(k^5)$. We prove that every yes-instance
has a minimum solution in which each added pair either is the
missing edge of an induced diamond in the preprocessed graph
or has an endpoint of degree three in such a diamond.
Second, we modify the marking procedure so that only $O(k)$
additional vertices are charged to each such pair.
Combining these two improvements yields an $O(k^6)$-vertex kernel.

Section~\ref{sec:preliminaries} introduces notation and clique properties.
Sections~\ref{sec:rules} and~\ref{sec:typeI} give the inherited reductions and
bounds on vertices in type-I cliques. Section~\ref{sec:typeII}
gives the restriction on additions, the marking procedure and
its safeness proof, and the complete kernelization algorithm.
Section~\ref{sec:conclusion} gives the conclusion.

\section{Preliminaries}\label{sec:preliminaries}
All graphs are finite, simple, and undirected. Let $G=(V,E)$
have \emph{vertex set} $V$ and \emph{edge set} $E$. We write
$N_G(v)$ for the \emph{open neighborhood} of $v$ and omit the
graph subscript when it is clear. A \emph{pair} $uv$ is an
unordered pair of distinct vertices; it is a \emph{nonedge} if
$uv\notin E$. For $U\subseteq V$, let $G[U]$ denote the
\emph{induced subgraph} on $U$ and let $G-U=G[V\setminus U]$.
For $F^-\subseteq E$ and $F^+\subseteq\binom V2\setminus E$,
let $G-F^-$ and $G+F^+$ denote the graphs obtained by deleting
the edges in $F^-$ and adding the nonedges in $F^+$, respectively.
For singleton sets, we omit braces and write $G-v$, $G-e$,
or $G+e$, as appropriate.
A \emph{diamond} is $K_4$ with one edge removed. A graph is
\emph{diamond-free} if it contains no diamonds as induced subgraphs.

An \emph{edit set} is a disjoint union $F=F^+\uplus F^-$, where
$F^+\subseteq\binom{V(G)}2\setminus E(G)$ and
$F^-\subseteq E(G)$. Let $G\triangle F=G+F^+-F^-$.
Let $(G,k)$ be an instance of \DFEE{}.
An edit set $F$ is a \emph{solution} to $(G,k)$ if it has size at most $k$ and makes
$G\triangle F$ diamond-free. A \emph{minimum solution} has
minimum cardinality among all edit sets producing a diamond-free
graph.

Following Cao et al.~\cite{CaoRSY22}, a \emph{maximal clique} is of
\emph{type~I} if it shares at least two vertices with another
maximal clique; otherwise it is of \emph{type~II}. A maximal
clique is \emph{large} if it has at least $3k+2$ vertices and
\emph{small} otherwise. Let $\Ksmall$, $\Klarge$, and $\Ktwo$
denote the small type-I, large type-I, and type-II maximal
cliques. Define
\[
 S=\bigcup_{K\in\Ksmall}K,
 \qquad
 T=V(G)\setminus\bigcup_{K\in\Ksmall\cup\Klarge}K.
\]
We call vertices of $V(G)\setminus T$ \emph{type-I vertices}
and vertices of $T$ \emph{type-II vertices}. A type-II vertex
belongs to no type-I maximal clique. In particular, a vertex
belonging to cliques of both types is a type-I vertex under
this convention.

A graph is diamond-free if and only if every edge belongs to a
unique maximal clique. Equivalently, all its maximal cliques
are of type~II. A vertex belongs to a type-I maximal clique if
and only if it belongs to an induced diamond
\cite[Section~2]{CaoRSY22}. We use two consequences: every
vertex outside a type-II clique has at most one neighbor in it,
and $G[N_G(x)]$ is a disjoint union of cliques for $x\in T$.
For the first, two neighbors would extend to another maximal
clique sharing an edge. For the second, an induced three-vertex
path in the neighborhood would form a diamond with $x$.

We also use the following replacement fact~\cite{CaoRSY22}.
\begin{proposition}\label{prop:replacement}
Let $H$ be diamond-free and $U\subseteq V(H)$. If every vertex
outside $U$ has at most one neighbor in $U$, replacing $H[U]$
by any diamond-free graph on $U$ preserves diamond-freeness.
\end{proposition}

\section{Basic reduction rules}\label{sec:rules}
We use the following rules and structural facts of Cao
et al.~\cite{CaoRSY22}. The first two rules force edits; the
third reduces large type-I cliques.

\begin{reductionrule}\label{rule:add}
For a nonedge $pq$, if $G[N(p)\cap N(q)]$ contains a matching
of size $k+1$, add $pq$ and decrease $k$ by one.
\end{reductionrule}
\begin{reductionrule}\label{rule:delete}
For an edge $pq$, if the complement of $G[N(p)\cap N(q)]$
contains a matching of size $k+1$, delete $pq$ and decrease
$k$ by one.
\end{reductionrule}
Each matching gives $k+1$ induced diamonds whose sets of pairs
intersect only in $pq$. A solution leaving $pq$ unchanged
would therefore need at least $k+1$ edits.
We apply them while $k>0$ and test diamond-freeness if $k=0$. We call an instance
a \emph{reduced instance} if neither Reduction Rule~\ref{rule:add}
nor Reduction Rule~\ref{rule:delete} applies.

\begin{proposition}\label{prop:immutable}
No solution of size at most $k$ deletes an edge with $k+1$
pairwise adjacent common neighbors or adds a nonedge with
$k+1$ pairwise nonadjacent common neighbors.
\end{proposition}

For a reduced instance, the common neighborhood of each edited
pair has the following bound~\cite[Section~2]{CaoRSY22}.
\begin{proposition}\label{prop:common-bound}
If $F$ is a solution to a reduced instance $(G,k)$ and $ab\in F$,
then $|N(a)\cap N(b)|\le3k$.
\end{proposition}
\begin{proof}
For $ab\in F^-$, take a maximum matching in the complement of
$G[N(a)\cap N(b)]$. Its at most $2k$ endpoints leave a clique
of size at most $k$, by Proposition~\ref{prop:immutable}. For $ab\in F^+$,
use a maximum matching in $G[N(a)\cap N(b)]$ instead; its
unmatched vertices form an independent set of size at most $k$.
\end{proof}

We will also use these inherited structural properties
\cite[Sections~2 and~3.2]{CaoRSY22}.
\begin{proposition}\label{prop:structure}
For a reduced instance $(G,k)$, the following hold.
\begin{enumerate}[label=(\roman*),leftmargin=*]
\item Two large maximal cliques intersect in at most one vertex.
\item Every large maximal clique remains a maximal clique
in the graph produced by any solution.
\item If $(G,k)$ is a yes-instance, every edge added by a
minimum solution has both endpoints in $S$.
\item For any nonedge $pq$, the set $(N(p)\cap N(q))\setminus S$
is independent. If a solution adds $pq$, this set has size at most $k$.
\end{enumerate}
\end{proposition}

The following reduction rule is used to bound the sizes of large type-I
maximal cliques.

\begin{reductionrule}\label{rule:large}
In a reduced instance, let $K$ be a large type-I maximal clique
with $|K|\ge3k+3$. Delete $x\in K$ if $x\notin S$, $x$
belongs to no other type-I maximal clique, and every type-II
maximal clique containing $x$ is disjoint from $S$.
\end{reductionrule}
In our kernelization, we first apply Reduction Rules~\ref{rule:add}
and~\ref{rule:delete} exhaustively while $k>0$.
If $k=0$, we test diamond-freeness directly.
Otherwise, we apply Reduction Rule~\ref{rule:large} exhaustively,
keeping $k$ unchanged. In the following sections, we call an instance reduced if all reduction rules above cannot be applied anymore.

\section{Bounding type-I vertices}\label{sec:typeI}
We recall the bounds on type-I vertices proved by Cao et al.
\cite[Section~3.1]{CaoRSY22}. Throughout this section,
instance $(G,k)$ is reduced. For a minimum solution $F$ of a
yes-instance, let
\begin{equation}\label{eq:solution-sets}
 X=\bigcup_{ab\in F}\{a,b\},
 \qquad
 Y=\bigcup_{ab\in F}(N(a)\cap N(b)).
\end{equation}
Then $|X|\le2k$ and $|Y|\le3k^2$ by Proposition~\ref{prop:common-bound}.
The following lemma also bounds the number of small type-I
maximal cliques needed to cover $S\setminus(X\cup Y)$.
We use this bound later to count the vertices marked for
adjacent pairs in $S$.

\begin{lemma}\label{lem:small-cover}
For every minimum solution $F$ of a reduced yes-instance,
at most $6k^2$ small type-I maximal cliques cover
$S\setminus(X\cup Y)$. Moreover, $|S|\le18k^3+2k$.
\end{lemma}
\begin{proof}
Let $\mathcal C$ consist of the small type-I maximal cliques
meeting $S\setminus(X\cup Y)$. A vertex outside $X\cup Y$
cannot have degree three in an original diamond: any edit
on that diamond either contains the vertex or has both endpoints
in its neighborhood. Thus such a vertex cannot belong to the
intersection of two maximal cliques sharing an edge.

We show that members of $\mathcal C$ intersect in at most one
vertex. Suppose $K,L\in\mathcal C$ share an edge $ab$. Choose
$v\in K\setminus(X\cup Y)$ and $u\in L\setminus(X\cup Y)$.
The preceding observation implies $v\notin L$. By maximality
of $L$, some $q\in L$ is nonadjacent to $v$. The vertices
$v,a,b,q$ induce a diamond. No pair incident to $v$ is edited.
Nor is any pair inside $L$: a pair containing $u$ would imply
$u\in X$, and any other pair would imply $u\in Y$. The
diamond therefore survives, a contradiction.

Now take $K\in\mathcal C$ and $v\in K\setminus(X\cup Y)$.
Since $K$ is of type~I, it shares an edge $ab$ with another
maximal clique $L$. Again $v\notin L$, so choose $q\in L$
nonadjacent to $v$. In the diamond $v,a,b,q$, pairs incident
to $v$ cannot be edited, and $ab$ cannot be deleted because
$v\notin Y$. Hence at least one of $qa,qb$ is deleted.
The clique $K$ contains an endpoint of that deleted edge and
a common neighbor of its endpoints.

A deleted edge has at most $3k$ common neighbors. Each choice
of its endpoint and a common neighbor occurs in at most one
member of $\mathcal C$, since two members cannot share an edge.
Therefore $|\mathcal C|\le2\cdot3k\cdot k=6k^2$.
Each member contains at least two vertices of $X\cup Y$:
the deleted-edge endpoint and its common neighbor. Its size
is at most $3k+1$, so it covers at most $3k-1$ vertices outside
$X\cup Y$. Consequently,
\[
 |S|\le |X\cup Y|+6k^2(3k-1)\le18k^3+2k.\qedhere
\]
\end{proof}

\begin{lemma}\label{lem:large-bound}
A reduced yes-instance has at most $6k^2$ large type-I maximal
cliques. If Reduction Rule~\ref{rule:large} is not applicable, each has size at
most $18k^3+6k^2+2k$.
\end{lemma}
\begin{proof}
Fix a minimum solution $F$. By Proposition~\ref{prop:structure}, a large
maximal clique $K$ remains maximal in the diamond-free graph
$G\triangle F$. Thus every outside vertex has at most one
neighbor in $K$ in that graph. Since $K$ is originally of
type~I, an outside vertex has two original neighbors $a,b$
in $K$, and at least one of these two incident edges is deleted.
The clique contains an endpoint and an original common neighbor
of that deleted edge. Distinct large cliques intersect in at
most one vertex, so counting these choices as above gives
at most $6k^2$ cliques.

Suppose $|K|\ge3k+3$ and the rule is not applicable. Each vertex
of $K\setminus S$ either lies in a type-II clique meeting $S$
or belongs to another type-I clique, which must also be large.
There are at most $6k^2$ vertices of the second kind, since
other large cliques meet $K$ in at most one vertex. For the
first kind, choose an incident type-II edge to a vertex of
$S\setminus K$. A vertex of $S\setminus K$ supports at most
one such edge: two neighbors in $K$ would extend to a maximal
clique sharing an edge with $K$, contradicting the type-II
status of the chosen edge. Hence the first kind contributes
at most $|S\setminus K|$ vertices. Together with $K\cap S$,
this gives
\[
 |K|\le |S|+6k^2\le18k^3+6k^2+2k.
\]
Cliques of size $3k+2$ already satisfy the bound.
\end{proof}

\begin{proposition}\label{prop:preprocess}
In polynomial time, a reduced instance is either correctly
rejected or transformed into an equivalent reduced instance
satisfying
\begin{align*}
 |S|&\le18k^3+2k,\\
 |V(G)\setminus T|
 &\le18k^3+2k+6k^2(18k^3+6k^2+2k)=O(k^5).
\end{align*}
\end{proposition}
\begin{proof}
Apply Reduction Rule~\ref{rule:large} exhaustively,
keeping $k$ unchanged. Vertex deletion cannot make Reduction
Rule~\ref{rule:add} or Reduction Rule~\ref{rule:delete} applicable,
so none of the three rules applies when this process terminates.
Then test the two displayed bounds on the computed vertex sets.
Reduction Rule~\ref{rule:large} preserves equivalence. The bounds are
necessary for a yes-instance by
Lemmas~\ref{lem:small-cover} and~\ref{lem:large-bound}, so rejecting when
one fails is safe. All operations are polynomial-time by the
inherited preprocessing algorithm.
\end{proof}

From now on, $G,k,S,T$ denote this preprocessed instance and
remain fixed. All original cliques and neighborhoods refer to
$G$ unless another graph is specified. Only vertices of $T$
will be deleted. The sets $X,Y$ and the cover in
Lemma~\ref{lem:small-cover} are used in size proofs.

\section{Bounding type-II vertices}\label{sec:typeII}
We now give a reduction for the vertices of $T$. First, we
identify a set $\mathcal P$ of $O(k^5)$ nonedges and
refine it to a set $A$ such that, for every yes-instance, there
exists a minimum solution whose additions belong to $A$.
We then give a marking procedure, bound the number of marked
vertices in $T$, and prove that deleting unmarked vertices
preserves the existence of a solution whose additions belong
to $A$. Finally, we encode this restriction to $A$ with new vertices
to obtain Reduction Rule~\ref{rule:mark} for the original problem.

\subsection{Restricting the additions}\label{sec:pairs}
Cao et al.~\cite[Lemma~7]{CaoRSY22} proved that every edge
added by a minimum solution to a reduced instance has both
endpoints in $S$; see Proposition~\ref{prop:structure}. We strengthen this
restriction in two steps. First, we identify a set $\mathcal P$
of $O(k^5)$ nonedges in $S$. We then define
$A\subseteq\mathcal P$ and prove that, if $(G,k)$ is a
yes-instance, there exists a minimum solution $F$ with
$F^+\subseteq A$.

Let $Z$ be the vertices that have degree three in some induced diamond of $G$, and let
\[
 \mathcal D=\left\{pq\in\binom S2\setminus E(G):
   pq\text{ is the missing edge of an induced diamond of }G\right\}.
\]
Define
\begin{equation}\label{eq:pair-family}
 \mathcal P=
 \left\{pq\in\binom S2\setminus E(G):p\in Z\text{ or }q\in Z\right\}
 \cup\mathcal D.
\end{equation}
A vertex $v$ lies outside $Z$ if and only if $G[N(v)]$ is a
disjoint union of cliques. A nonedge $pq$ is the missing edge
of an induced diamond if and only if $G[N(p)\cap N(q)]$
contains an edge: its endpoints, together with $p,q$, induce
the required diamond.

Lemma~\ref{lem:normal-form} shows that every yes-instance has a
minimum solution whose additions belong to $\mathcal P$.
Lemma~\ref{lem:pair-bounds} bounds $|\mathcal P|$ by $O(k^5)$.
We compute $Z,\mathcal D,\mathcal P$ and reject the instance
if $|\mathcal P|$ exceeds the bound given by Lemma~\ref{lem:pair-bounds}.
Thus this bound holds for every instance that proceeds to
the marking procedure.

\begin{lemma}\label{lem:normal-form}
If $(G,k)$ is a yes-instance, there exists a minimum solution
$F$ such that $F^+\subseteq\mathcal P$.
\end{lemma}
We first prove the replacement statement used in its proof.

\begin{lemma}\label{lem:completion}
Let $M$ be a graph with a nonedge $pq$. Suppose that
$M[N_M(p)]$ and $M[N_M(q)]$ are disjoint unions of cliques,
and that $N_M(p)\cap N_M(q)$ is independent. There is a
diamond-free graph $L$ on $V(M)$ with $pq\notin E(L)$ and
\[
 |E(M)\triangle E(L)|\le\binom{|V(M)|}{2}-|E(M)|.
\]
\end{lemma}
\begin{proof}
We repeatedly remove a vertex of degree at most half the current
order until one of $p,q$ is removed. The hypotheses persist in
every induced subgraph containing both endpoints. We show
that a suitable vertex can always be chosen from $\{p,q\}$ or
their common neighborhood.

In the current induced graph, still denoted $M$, let $n=|V(M)|$
and partition $V(M)\setminus\{p,q\}$ into
\begin{align*}
 C&=N_M(p)\cap N_M(q), & t&=|C|,\\
 A_p&=N_M(p)\setminus N_M(q), & a&=|A_p|,\\
 A_q&=N_M(q)\setminus N_M(p), & b&=|A_q|,\\
 D&=V(M)\setminus(\{p,q\}\cup A_p\cup A_q\cup C), & d&=|D|.
\end{align*}
Thus $n=2+a+b+t+d$. If neither endpoint has degree at most
$n/2$, then $a+b+2t>n$, so $t>d+2$ and $t\ge3$.
Every vertex of $A_p$ has at most one neighbor in $C$:
two such neighbors would form an induced three-vertex path
in $M[N_M(p)]$. The same holds for $A_q$. Since $C$ is
independent,
\[
 \sum_{c\in C}\deg_M(c)\le2t+a+b+td.
\]
The average degree in $C$ is at most $2+d+(a+b)/t<n/2$, since
\[
 \frac n2-\left(2+d+\frac{a+b}{t}\right)
 =\frac{t-d-2}{2}+(a+b)\left(\frac12-\frac1t\right)>0.
\]
Hence a suitable common neighbor exists.

When the selected vertex $v$ has degree $r\ge1$, keep one
of its original edges to the remaining vertices and delete
the other $r-1$. Leave its original nonedges absent. Compared
with completing the current graph, the cost on pairs incident
to $v$ changes by
\[
 (r-1)-(n-1-r)=2r-n\le0.
\]
If $r=0$, leave $v$ isolated, saving $n-1$ additions. Remove
$v$ from further consideration. If $v$ is neither $p$ nor $q$,
repeat; otherwise complete the remaining graph to a clique.
Each pair is counted once, so the total cost does not exceed
the original completion cost.

Start with the final clique and reinsert the removed vertices
in reverse order. Each has at most one neighbor among the
vertices already present, so the resulting graph is diamond-free.
When $p$ or $q$ was removed, only an original incident edge
could be kept. Thus $pq$ remains absent.
\end{proof}

We now apply Lemma~\ref{lem:completion} to prove
Lemma~\ref{lem:normal-form}.

\begin{proof}[Proof of Lemma~\ref{lem:normal-form}]
We first choose a minimum solution $F$ with
the fewest additions. Suppose that $pq\in F^+$ satisfies neither
condition, and let $U$ be the maximal clique of $H=G\triangle F$
containing $pq$. Since $pq$ satisfies neither condition,
$G[N(p)]$ and $G[N(q)]$ are disjoint unions of cliques,
and $N(p)\cap N(q)$ is independent. These properties persist
in the induced subgraph $M=G[U]$, so Lemma~\ref{lem:completion}
applies. The current editing cost inside $U$ is
$\binom{|U|}{2}-|E(G[U])|$, because $H[U]$ is complete.
Replace $H[U]$ by the graph supplied by that lemma.

Every vertex outside the maximal clique $U$ has at most one
neighbor in $U$ in $H$, so Proposition~\ref{prop:replacement} preserves
diamond-freeness. The replacement costs no more, introduces
no new addition, and removes $pq$ from $F^+$. This gives either a smaller
solution or a minimum solution with fewer additions, a
contradiction. For the fixed reduced instance, all addition
endpoints of this minimum solution lie in $S$ by
Proposition~\ref{prop:structure}. Hence its additions belong to $\mathcal P$.
\end{proof}

\begin{lemma}\label{lem:pair-bounds}
Every reduced yes-instance satisfies
\begin{equation}\label{eq:p-bound}
 |\mathcal P|\le(3k^2+4k)|S|+k\binom{3k}{2}=O(k^5).
\end{equation}
\end{lemma}
\begin{proof}
Let $s=|S|$. Fix a minimum solution $F$ and let $X,Y$ be as in
\eqref{eq:solution-sets}. Then $|X|\le2k$ and $|Y|\le3k^2$.
For $v\in Z$, take an induced diamond in which $v$ has degree
three. Some pair on the diamond is edited. If it contains $v$,
then $v\in X$; otherwise both endpoints are neighbors of $v$,
so $v\in Y$. Thus $Z\subseteq X\cup Y$, and hence
\[
 |Z|\le3k^2+2k.
\]

At most $2ks$ pairs of $\mathcal D$ have an endpoint in $X$.
For any remaining $pq\in\mathcal D$, take a diamond whose
degree-two vertices are $p,q$ and whose degree-three vertices
are $a,b$. No pair incident to $p$ or $q$ is edited, so $ab$
must be deleted. Both $p,q$ lie in $N(a)\cap N(b)$, which has
at most $3k$ vertices. Each of the at most $k$ deleted edges
accounts for at most $\binom{3k}{2}$ pairs. Therefore,
\[
 |\mathcal D|\le2ks+k\binom{3k}{2}.
\]
Combining these estimates with
$|\mathcal P|\le |Z|s+|\mathcal D|$ gives \eqref{eq:p-bound},
where the asymptotic bound follows from $s=O(k^3)$.
\end{proof}

\paragraph{}
We further restrict additions using the edits they force.
For $e=pq\in\mathcal P$, let $C_e=(N(p)\cap N(q))\setminus S$.
This set is independent by Proposition~\ref{prop:structure}. For $u\in C_e$,
let $K_p(e,u)$ be a maximal clique containing $pu$,
and define $K_q(e,u)$ analogously. Two maximal cliques containing
$pu$ would both be of type~I and large, as $u\notin S$,
contradicting Proposition~\ref{prop:structure}. Thus $K_p(e,u)$ and $K_q(e,u)$ are unique.
The cliques $K_p(e,u)$ and $K_q(e,u)$ are distinct, since $pq$
is a nonedge. Each is of type~II or large and of type~I.

For a type-II maximal clique $K$ containing an edge, define
\[
 c(K)=\max\{1,|K|-2\}.
\]
For a large type-I clique, set $c(K)=\infty$, since no
solution can delete an internal edge. For a type-II clique $K$,
we will show that making $G[K]$ noncomplete by deletions requires
at least $c(K)$ edits. If
$K_p(e,u)$ and $K_q(e,u)$ both have size two and are of type~II, let
$a(e,u)=0$. Otherwise, let
\[
 a(e,u)=\min\{c(K_p(e,u)),c(K_q(e,u))\}.
\]
Define
\begin{equation}\label{eq:candidates}
 A=\left\{e\in\mathcal P: |C_e|\le k\ \text{and}\quad
             \sum_{u\in C_e}a(e,u)\le k-1\right\}.
\end{equation}
A solution $F$ is \emph{$A$-restricted} if $F^+\subseteq A$.
There is no restriction on its deletions.

\paragraph{}
We first prove that if we delete an edge from a clique $K$,
we need to delete at least $|K|-2$ edges in $K$.
We then show that, for every yes-instance,
there exists a minimum solution $F$ with
$F^+\subseteq A$.
\begin{lemma}\label{lem:clique-cost}
If deleting edges from a clique on $t\ge2$ vertices produces a
diamond-free graph that is not a clique, at least
$t-2$ edges are deleted.
\end{lemma}
\begin{proof}
Choose a nonedge $ab$ in the resulting graph and let $C$ be its
common neighborhood. The set $C$ is independent, since an edge
in $C$ would form a diamond with $a,b$. The deletions include
$ab$, at least one edge from $\{a,b\}$ to each vertex outside
$C\cup\{a,b\}$, and every original edge within $C$. Their
number is at least
\[
 1+(t-2-|C|)+\binom{|C|}{2}\ge t-2.\qedhere
\]
\end{proof}

\begin{lemma}\label{lem:charge}
If a solution $F$ contains $e\in \mathcal P$ in $F^+$, then
$\sum_{u\in C_e}a(e,u)\le k-1$.
\end{lemma}
\begin{proof}
Fix $e=pq$. For each $u\in C_e$, let $Q(e,u)$ contain the
following pairs:
\begin{enumerate}[label=(\roman*),leftmargin=*]
\item all internal pairs of each type-II clique among
$K_p(e,u)$ and $K_q(e,u)$;
\item $qz$ for $z\in K_p(e,u)\setminus\{p,u\}$, if
$K_p(e,u)$ is of type~II;
\item $pz$ for $z\in K_q(e,u)\setminus\{q,u\}$, if
$K_q(e,u)$ is of type~II.
\end{enumerate}
The pairs in (i) are original edges. Those in (ii) and (iii)
are original nonedges: for example, $q$ already has the neighbor
$u$ in $K_p(e,u)$ and cannot have a second neighbor in a type-II
clique. We show that $F$ edits at least $a(e,u)$ pairs of $Q(e,u)$
and that these sets are disjoint for different $u$.

\paragraph{}
Write $K=K_p(e,u)$, $L=K_q(e,u)$, and $H=G\triangle F$.
Suppose first that $K,L$ are both of type~II. If $H[K]$ is
not a clique, Lemma~\ref{lem:clique-cost} gives at least $c(K)$
deletions in $Q(e,u)$; the same argument applies to $L$.
Otherwise both cliques remain complete. Since $pq$ is added,
each $z\in K\setminus\{p,u\}$ forces the addition of $qz$
to avoid a diamond on $\{p,u,q,z\}$. Symmetrically, each
$z\in L\setminus\{q,u\}$ forces $pz$. These are
$|K|+|L|-4$ distinct additions. If at least one clique has size
three or more, this number is at least $\min\{c(K),c(L)\}$.
If both have size two, the required lower bound is $a(e,u)=0$.

Otherwise, by symmetry, assume that $K$ is large and of type~I.
The only original neighbor of $q$ in $K$ is $u$: a second
neighbor would give a maximal clique sharing an edge with $K$,
and that clique would also be large because it contains
$u\notin S$. This contradicts Proposition~\ref{prop:structure}.
No edge of $K$ is deleted by Proposition~\ref{prop:immutable}.
If $qu$ were not deleted, avoiding the diamonds just described would
require $|K|-2\ge3k>k$ additions. Hence $qu$ is deleted.
The clique $L$ must therefore be of type~II, and
Lemma~\ref{lem:clique-cost} gives at least $c(L)=a(e,u)$ edits in
$Q(e,u)$. In particular, $e$ cannot be added if both $K_p(e,u)$ and
$K_q(e,u)$ are large and of type~I.

\paragraph{}
We next prove that the sets $Q(e,u)$ are pairwise disjoint.
For distinct $u\in C_e$, the cliques on the $p$-side are
distinct because $C_e$ is independent; likewise on the $q$-side.
A clique on one side cannot equal a clique on the other, since
$pq$ is a nonedge. Distinct type-II cliques share at most one
vertex, so their internal edge sets are disjoint. An internal
edge cannot equal a pair in (ii) or (iii), which is a nonedge.
Two pairs $qz$ from different $p$-side cliques cannot coincide,
since those cliques would share $p,z$; the other side is
symmetric. Finally, a pair $qz$ from (ii) cannot equal a pair
$pz'$ from (iii), since this would require the excluded pair
$pq$. Thus the sets $Q(e,u)$ are pairwise disjoint, and none
contains $pq$. Summing these lower bounds and counting $pq$ itself
gives $|F|\ge1+\sum_{u\in C_e}a(e,u)$.
\end{proof}

\begin{corollary}\label{cor:candidates}
The reduced instance $(G,k)$ is a yes-instance if and only
if there exists an $A$-restricted solution.
\end{corollary}
\begin{proof}
By Lemma~\ref{lem:normal-form}, for every yes-instance there exists a
minimum solution $F$ with $F^+\subseteq\mathcal P$.
Each addition satisfies
\eqref{eq:candidates} by Proposition~\ref{prop:structure} and Lemma~\ref{lem:charge}.
The reverse direction is immediate.
\end{proof}

\subsection{The Marking Procedure}\label{sec:charging}

We now use the set $A$ from Section~\ref{sec:pairs} to mark
vertices that will be retained. We mark every
type-I vertex, every common neighbor outside $S$ of a pair in
$A$, and up to $k+1$ common neighbors outside $S$ of each
adjacent pair in $S$. For each type-II maximal clique $K$,
we define a bound $B(K)$ with the following
property: if $K$ contains an unmarked vertex and $|K|>B(K)+2$,
every minimum $A$-restricted solution of $(G,k)$ preserves all
edges inside $K$. When $B(K)>0$, we mark additional vertices
of $K$ until at least $\min\{|K|,B(K)+2\}$ of its vertices are
marked. We prove below that deleting all unmarked vertices is
safe when additions are restricted to $A$.

We first define the weights used to compute $B(K)$, then describe
the marking procedure, bound the marked vertices, and prove
the equivalence for $A$-restricted solutions. Finally, we combine
vertex deletion with a construction that encodes this restriction
and prove Reduction Rule~\ref{rule:mark} safe.

For a type-II maximal clique $K$ containing an edge, let
$d(K)=|K|-1$; for a large type-I clique, let $d(K)=\infty$.

For $e\in A$ and $u\in C_e$, define
\[
 w(e,u)=\min\{d(K_p(e,u)),d(K_q(e,u))\}.
\]
If both $K_p(e,u),K_q(e,u)$ were large and of type~I, then
$a(e,u)=\infty$, contradicting \eqref{eq:candidates} for $e\in A$.
Hence at least one is of type~II, and $w(e,u)$ is a positive integer.
For each type-II maximal clique $K$ containing an edge, let
\begin{equation}\label{eq:clique-budget}
 B(K)=\sum_{\substack{e=pq\in A,\ u\in C_e\\
                   K\in\{K_p(e,u),K_q(e,u)\}}}w(e,u).
\end{equation}
An empty sum is zero. These values are computed in $G$ before
any vertex is deleted.

\paragraph{Marking Procedure.}Initially, no vertex is marked. Mark vertices as follows.
\begin{enumerate}[label=(\roman*),leftmargin=*]
\item\label{mark:typeI} Mark every vertex of $V(G)\setminus T$.
\item\label{mark:neighbors} For each $e\in A$, mark every vertex
of $C_e$. For each pair of adjacent vertices $p,q\in S$, mark
all their common neighbors outside $S$ if there are at most
$k+1$; otherwise, arbitrarily mark $k+1$ such common neighbors.
\item\label{mark:cliques} For each type-II maximal clique $K$
with $B(K)>0$, arbitrarily mark additional vertices of $K$ until
at least $\min\{|K|,B(K)+2\}$ vertices of $K$ are marked.
\end{enumerate}
Let $R$ be the set of marked vertices. The sets $A,R$ and the
values $B(K)$ remain fixed in the marking procedure.



\paragraph{}
We bound the number of marked vertices step by step.
Step (i) marks $O(k^5)$ type-I vertices by
Proposition~\ref{prop:preprocess}.
In step (ii), each pair in $A$ marks at most $k$ vertices
outside $S$, by \eqref{eq:candidates}.
An edge in a type-I maximal clique has no common neighbor in
$T$: a maximal clique containing the resulting triangle is
either that clique or shares the edge with it, and is therefore
of type~I. Thus only edges of $G[S]$ belonging to type-II
maximal cliques can mark additional vertices of $T$.
The next lemma bounds the number using
Lemma~\ref{lem:small-cover}.
\begin{lemma}\label{lem:edge-bound}
Every reduced yes-instance has at most
$(9k^2+2k)|S|=O(k^5)$ edges in $G[S]$ that belong to type-II
maximal cliques.
\end{lemma}
\begin{proof}
Fix a minimum solution and let $Q=S\cap(X\cup Y)$, using
\eqref{eq:solution-sets}. By Lemma~\ref{lem:small-cover}, at most
$6k^2$ small type-I maximal cliques cover $S\setminus Q$.
At most $|Q||S|\le(3k^2+2k)|S|$ such edges meet $Q$.

Each covering clique $K$ meets at most $|S|$ such edges.
None is internal to $K$, since an internal edge
belongs to a type-I clique. Each vertex $v\in S\setminus K$
has at most one such edge into $K$. Otherwise, if
$vu$ belongs to a type-II maximal clique and $v$ has another neighbor $z\in K$,
a maximal clique containing $v,u,z$ shares $uz$ with $K$.
It is of type~I, contradicting that $vu$ belongs to a type-II
clique. Every remaining edge meets a covering clique. The total
number of such edges is therefore at most
\[
 (3k^2+2k)|S|+6k^2|S|=(9k^2+2k)|S|.\qedhere
\]
\end{proof}
Count the edges of $G[S]$ belonging to type-II maximal cliques
and reject if their number exceeds $(9k^2+2k)|S|$.
By Lemma~\ref{lem:edge-bound}, this test is safe and ensures the
bound on every instance that proceeds to the marking procedure.

\paragraph{}
In step (iii), each clique $K$ with $B(K)>0$ requires at most
$B(K)+2\le3B(K)$ additional marked vertices.
Each weight $w(e,u)$ contributes to at most two values $B(K)$.
It therefore suffices to bound the total weight for each pair
$e\in A$, as follows.
\begin{corollary}\label{cor:weight}
For every $e\in A$,
\[
 \sum_{u\in C_e}w(e,u)\le k-1+|C_e|\le2k-1.
\]
\end{corollary}
\begin{proof}
For every type-II clique $K$, we have $d(K)\le c(K)+1$.
It follows that $w(e,u)\le a(e,u)+1$ unless both
$K_p(e,u),K_q(e,u)$ have size two. In that case the same
inequality holds, since $w(e,u)=1$ and $a(e,u)=0$.
Summing and applying \eqref{eq:candidates} proves the claim.
\end{proof}


\paragraph{}
Combining these bounds, we show that the marking procedure
marks $O(k^6)$ vertices in $T$ and can be performed in
polynomial time.
\begin{lemma}\label{lem:marked-size}
The marking procedure can be performed in polynomial time
and marks $O(k^6)$ vertices in $T$.
\end{lemma}
\begin{proof}
Let $W=\sum_{e\in A}\sum_{u\in C_e}w(e,u)$.
Charge each vertex of $T$ marked in step (ii) to a pair for
which it was marked. At most $k$ vertices are charged to each
pair in $A$. For adjacent pairs in $S$, at most $k+1$ vertices
are charged to each edge. An edge in a type-I maximal clique
marks no vertex of $T$, as observed above.
By Lemma~\ref{lem:edge-bound} and its rejection test, at most
$(9k^2+2k)|S|$ edges can contribute, giving at most
$(k+1)(9k^2+2k)|S|$ marked vertices of $T$.

For a clique $K$ with $B(K)>0$, step (iii) marks at most
$B(K)+2\le3B(K)$ additional vertices. Distribute these vertices
among the summands of $B(K)$, assigning at most $3w(e,u)$ to
each summand, and charge them to $e$. Each summand $w(e,u)$
occurs in at most two values $B(K)$, so at most $6w(e,u)$
vertices are charged to $e$ through that summand. Counting a
vertex for more than one clique only increases this upper bound.
The number of vertices charged to $e\in A$ is therefore at most
\[
 k+6\sum_{u\in C_e}w(e,u)\le k+6(2k-1)=O(k).
\]
Summing gives the stated bound.
\[
 |R\cap T|\le k|A|+(k+1)(9k^2+2k)|S|+6W.
\]
By Corollary~\ref{cor:weight},
$W\le(2k-1)|A|$. The size tests give
$|A|\le|\mathcal P|=O(k^5)$ and $|S|=O(k^3)$,
so $|R\cap T|=O(k^6)$.

For the running time, common neighborhoods are computed
directly. Each relevant clique $K_p(e,u)$ is
$\{p,u\}\cup(N(p)\cap N(u))$, and similarly for $K_q(e,u)$.
Such a clique is of type~II precisely when every outside vertex
has at most one neighbor in it. These tests compute the weights
and values $B(K)$ in polynomial time. Only cliques occurring
in \eqref{eq:clique-budget} have positive $B(K)$, so step (iii)
processes only polynomially many distinct cliques.
Thus all marking steps take polynomial time.
\end{proof}

\paragraph{}\label{sec:safeness}
We next prove that deleting unmarked vertices preserves
the existence of an $A$-restricted solution.
The key step is Lemma~\ref{lem:lift}.
Let $J$ be an induced subgraph of $G$ containing $R$, and let
$x\in V(J)\setminus R$ be an unmarked vertex.
To prove Lemma~\ref{lem:lift}, we will construct an $A$-restricted solution of $J$ from any
$A$-restricted solution $F$ of $J-x$, without increasing its size.
Since $x\in T$, every maximal clique of $G$ containing $x$
is of type~II. For each such clique $K$, write
$K_0=K\cap V(J-x)$.
The idea is to modify $F$ so that each $K_0$ is complete
and every vertex outside $K_0$ has at most one neighbor in it.
We can then add $x$ back with its original incident edges
without creating a diamond.
Original edges and cliques in this proof refer to $G$.

For later use, observe that every unmarked vertex $x$ satisfies
\begin{equation}\label{eq:no-neighborhood-additions}
 A\cap\binom{N_G(x)}2=\emptyset.
\end{equation}
Indeed, if $pq\in A$ and both endpoints were adjacent to $x$,
then $x\in C_{pq}$ and would be marked in step (ii).

\begin{lemma}\label{lem:lift}
For every induced subgraph $J$ of $G$ containing $R$ and every
$x\in V(J)\setminus R$, $(J,k)$ has an $A$-restricted solution
if and only if $(J-x,k)$ does.
\end{lemma}
We first prove the two lemmas used in its proof.

\begin{figure}[htbp]
\centering
\begin{tikzpicture}[
  x=1cm,y=1cm,
  font=\small,
  vertex/.style={circle,fill=black,draw=white,line width=.5pt,
    minimum size=5pt,inner sep=0pt,outer sep=0pt},
  edge/.style={draw=black,line width=.7pt,line cap=round},
  added/.style={draw=black,line width=.85pt,
    dash pattern=on 3.5pt off 2pt,line cap=round}
]
  \filldraw[fill=black!3,draw=black!65,line width=.6pt]
    (5,2.7) ellipse [x radius=2.2,y radius=1.7];

  \coordinate (y) at (.8,2.65);
  \coordinate (u) at (3.45,2.65);
  \coordinate (v) at (4.9,3.65);
  \coordinate (p) at (5,1.7);
  \coordinate (q) at (6.25,2.35);
  \coordinate (r) at (6.25,1.5);

  \draw[edge] (y)--(u)--(v);
  \draw[edge] (p)--(q)--(r)--cycle;
  \draw[added] (y)--(v);

  \node[vertex] at (y) {};
  \node[vertex] at (u) {};
  \node[vertex] at (v) {};
  \node[vertex] at (p) {};
  \node[vertex] at (q) {};
  \node[vertex] at (r) {};

  \node at (.8,2.98) {$y$};
  \node[anchor=west] at (3.78,2.32) {$u\notin S$};
  \node at (4.9,4.02) {$v\in S$};
  \node at (6.35,3.5) {$K_0$};
\end{tikzpicture}
\caption{Illustration of Lemmas~\ref{lem:representatives}
and~\ref{lem:exchange} in $H=(J-x)\triangle F$, where
\mbox{$K_0=K\cap V(J-x)$}.
The outside vertex $y$ has two neighbors in $K_0$:
$u\notin S$ via an original edge (solid), and $v\in S$
via an added edge $yv\in A$ (dashed).
Here $uv\in E(H)$; $H[K_0]$ need not be complete.}
\label{fig:two-neighbors}
\end{figure}
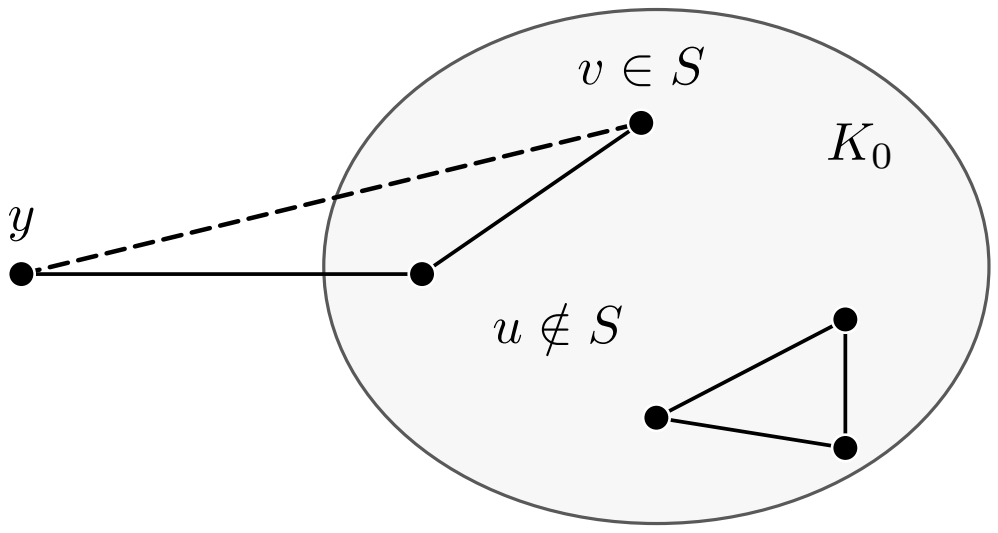

Recall that $K$ is a maximal clique of $G$ containing $x$, and
$K_0=K\cap V(J-x)$. We prove the following property of neighbors of $K_0$.
See Figure~\ref{fig:two-neighbors} for an illustration.
\begin{lemma}\label{lem:representatives}
Let $F$ be an $A$-restricted solution of $J-x$, and let
$H=(J-x)\triangle F$. Every vertex $y\in V(H)\setminus K_0$
has at most two neighbors in $K_0$. If it has two, one is
joined to $y$ by an original edge $yu$ with $u\notin S$,
and the other by an added edge $yv$ with $v\in S$.
\end{lemma}
\begin{proof}
Fix $y\in V(H)\setminus K$. Suppose that $y$ has two distinct
neighbors $v,w\in K_0\cap S$ in $H$. Since the unmarked vertex
$x$ is a common neighbor of $v,w$ outside $S$, step (ii) marks
$k+1$ other such common neighbors. They all belong to $K$, the
unique maximal clique containing $vw$. Together with $v,w$,
they form a clique $P$ of size $k+3$ in $J-x$. No edge of $P$
is deleted, by Proposition~\ref{prop:immutable}. Diamond-freeness
therefore forces $y$ to be adjacent to every vertex of $P$:
otherwise, a nonneighbor in $P$ would induce a diamond with
$y,v,w$. Since $y$ has at most one original neighbor in $K$,
this requires at least $k+2$ additions, contradicting $|F|\le k$.
Thus $y$ has at most one neighbor in $K_0\cap S$.

Every added edge from $y$ to $K_0$ ends in $S$, and $y$ has at
most one original neighbor in $K_0$. Hence $y$ has at most two
neighbors in $K_0$. If it has two, at least one incident edge
is added, with its endpoint in $S$. The other endpoint lies
outside $S$, so its incident edge is original.
\end{proof}

\paragraph{}\label{sec:exchange}
To handle an outside vertex with two neighbors in $K_0$, we
will remove its original edge $yu$. The following lemma
performs this modification while preserving diamond-freeness.
\begin{lemma}\label{lem:exchange}
Let $J$ be an induced subgraph of $G$, and let $F$ be an edit
set with $F^+\subseteq A$ such that $H=J\triangle F$ is
diamond-free. Let $L$ be a type-II maximal clique of $G$, and
let $u,y\in L\cap V(J)$ satisfy $u\notin S$ and $uy\in E(H)$.
There is an edit set $F'$ such that $J\triangle F'$ is
diamond-free and
\begin{gather*}
 uy\in F'^-,\qquad F'^+\subseteq F^+,\qquad
 F'^-\setminus F^-\subseteq E(G[L]),\\
 |F'|-|F|\le |L|-1.
\end{gather*}
The change from $H$ to $J\triangle F'$ only removes edges.
\end{lemma}
\begin{proof}
Let $Q$ be the unique maximal clique of $H$ containing $uy$,
and let $P=Q\cap L$ and $D=Q\setminus L$. Every $r\in D$
is adjacent to $u$ in $H$. Since $u\notin S$ and $F^+\subseteq A$,
this edge belongs to $G$. The type-II property of $L$ implies
that $r$ has no other neighbor in $L$ in $G$. Thus every pair
between $D$ and $P\setminus\{u\}$ belongs to $F^+$.

Replace $H[Q]$ by the disjoint union of the cliques
$D\cup\{u\}$ and $P\setminus\{u\}$. To obtain this graph,
add the $|P|-1$ original edges from $u$ to $P\setminus\{u\}$
to $F^-$, and remove the $|D|(|P|-1)$ pairs between $D$
and $P\setminus\{u\}$ from $F^+$. The increase in the number
of edits is
\[
 (|P|-1)(1-|D|)\le |P|-1\le |L|-1.
\]
In particular, $uy$ is deleted. All new deletions lie inside
$L$, and no addition is introduced. Every vertex outside $Q$
has at most one neighbor in $Q$, since $Q$ is a maximal clique
of the diamond-free graph $H$. Hence the resulting graph is
diamond-free by Proposition~\ref{prop:replacement}.
\end{proof}

\begin{proof}[Proof of Lemma~\ref{lem:lift}]
Restricting a solution of $J$ to $J-x$ proves the forward
direction. For the reverse, let $F$ be any $A$-restricted
solution of $J-x$. We modify $F$ and write
$H=(J-x)\triangle F$ for the current graph throughout.
For each maximal clique $K$ of $G$ containing $x$, we make
$K_0=K\cap V(J-x)$
complete and ensure that every outside vertex has at most one
neighbor in it. We can then add $x$ back to the edited graph.

\paragraph{}
Fix a maximal clique $K$ containing $x$ and at least one other
vertex. Since $x$ is unmarked, step (iii) of the marking
procedure implies $B(K)<d(K)$. If $B(K)>0$, at least
$B(K)+2$ marked vertices of $K$ belong to $K_0$.

If $B(K)=0$, no outside vertex has two neighbors in $K_0$.
Otherwise, Lemma~\ref{lem:representatives} gives an original edge
$yu$ with $u\notin S$ and an added edge $e=yv\in A$ with
$v\in K_0$. Then $u\in C_e$, and $K$ is the maximal clique
containing $uv$. The term $w(e,u)>0$ occurs in $B(K)$,
contradicting $B(K)=0$. We may therefore replace $H[K_0]$
by the original clique $G[K_0]$, removing its deleted edges
from $F^-$. This is safe by Proposition~\ref{prop:replacement}.

Now suppose $B(K)>0$, so $|K_0|\ge B(K)+2\ge3$.
If $H[K_0]$ is complete, every outside vertex has at most one
neighbor in $K_0$. Indeed, Lemma~\ref{lem:representatives}
bounds that number by two. A vertex with two neighbors in
$K_0$ would be nonadjacent to any third vertex there, inducing
a diamond together with its two neighbors. Thus no
modification is needed in this case.

Suppose $H[K_0]$ is not complete. By Lemma~\ref{lem:clique-cost},
at least $|K_0|-2\ge B(K)$ edges inside $K_0$ belong to $F^-$.
Let $Y$ be the set of outside vertices with two neighbors in
$K_0$ before we modify $F$. For each $y\in Y$,
Lemma~\ref{lem:representatives} identifies an original edge $yu(y)$
still present in $H$, with $u(y)\notin S$, and an added edge
$e(y)=yv(y)$ with $v(y)\in K_0\cap S$. Then
$u(y)\in C_{e(y)}$. The unique maximal cliques containing
$u(y)v(y)$ and $yu(y)$ are $K$ and a clique denoted $L(y)$,
respectively. Since the corresponding term occurs in $B(K)$,
\[
 w(e(y),u(y))\le B(K)<d(K).
\]
Hence $L(y)$ is of type~II and $w(e(y),u(y))=d(L(y))$.
Different vertices $y\in Y$ give different pairs $(e(y),u(y))$,
because $y$ is the unique endpoint of $e(y)$ outside $K$.
Therefore,
\begin{equation}\label{eq:exchange-sum}
 \sum_{y\in Y}d(L(y))\le B(K).
\end{equation}

Keep $Y,u(y),v(y),L(y)$ fixed during the following modifications.
Process the vertices of $Y$ in any order. If $y$ still has two
neighbors in $K_0$, apply Lemma~\ref{lem:exchange} to $L(y)$ and
$yu(y)$; otherwise skip $y$. Each process only removes edges
from the current graph, so it creates no new outside vertex
with two neighbors in $K_0$. Whenever a process is needed,
the two edges specified above are still present. These modifications
preserve diamond-freeness and introduce no additions, so
$F^+\subseteq A$ throughout. By \eqref{eq:exchange-sum}, the
total increase in the number of edits is at most $B(K)$.

Every outside vertex now has at most one neighbor in $K_0$.
Restore all deleted edges inside $K_0$ and remove them from
$F^-$. This is safe by Proposition~\ref{prop:replacement}.
Note that restoring these edges removes at least $B(K)$ pairs from $F^-$.
The number of edits removed is at least the increase due to
the processes. Thus, after all modifications for $K$ are
completed, $F$ is again an $A$-restricted solution and its size
has not increased.

Repeat this procedure for every maximal clique through $x$.
After processing, each nonempty $K_0$ induces a clique in $H$,
and every vertex outside $K_0$ has at most one neighbor in it.
By \eqref{eq:no-neighborhood-additions}, no pair
in $A$ joins distinct sets $K_0$. Add $x$ back with its original
incident edges in $J$. Its neighborhood is a disjoint union
of cliques, so it cannot have degree three in a diamond.
If it had degree two, the other degree-two vertex would lie
outside some $K_0$ and have two neighbors in that set, which
is also impossible. The resulting graph is therefore
diamond-free, and the number of edits has not increased.
An isolated vertex $x$ can be added back immediately.
\end{proof}

Every intermediate graph contains all marked vertices.
Lemma~\ref{lem:lift} applies repeatedly with the same $A,R$ and
values $B(K)$. Together with Corollary~\ref{cor:candidates}, this gives
\begin{equation}\label{eq:restricted-equivalence}
 (G,k)\text{ is a yes-instance}
 \quad\Longleftrightarrow\quad
 (G[R],k)\text{ has an $A$-restricted solution}.
\end{equation}

\paragraph{}\label{sec:restriction}
We now combine the marking procedure with a construction
that encodes the restriction to $A$ in an ordinary instance
of \DFEE{}.
\begin{reductionrule}\label{rule:mark}
Let $R$ be the set obtained by the marking procedure above,
and let $J=G[R]$.
For every $pq\in \mathcal P\setminus A$, introduce into $J$
$k+1$ new vertices, each with neighborhood exactly $\{p,q\}$.
All new vertices are pairwise nonadjacent. Denote the resulting
graph by $G'$. Replace $(G,k)$ by $(G',k)$, keeping $k$
unchanged.
\end{reductionrule}

The construction adds exactly $(k+1)|\mathcal P\setminus A|$ vertices, which is also bounded by $O(k^6)$.
We then prove that Reduction Rule~\ref{rule:mark} is safe.

\begin{lemma}\label{lem:restriction}
The instance $(J,k)$ has an $A$-restricted solution if and only
if $(G',k)$ is a yes-instance.
\end{lemma}
\begin{proof}
For the forward direction, let $F$ be an $A$-restricted
solution of $(J,k)$. Each pair in $\mathcal P\setminus A$
remains a nonedge in $J\triangle F$. Applying the same edits
to $G'$ leaves every new vertex with two nonadjacent neighbors.
No diamond can contain such a vertex, so $F$ also solves $(G',k)$.

\paragraph{}
For the reverse direction, suppose $(G',k)$ is a yes-instance.
Let $\mathcal P'$ and $A'$ be defined in $G'$ as $\mathcal P$
and $A$ are in $G$. We first show that $A'\subseteq A$.
Every type-I maximal clique of $G$ is fully retained in $J$.
Conversely, a type-I maximal clique of $J$ extends to one of
$G$, which is fully retained, so the two cliques coincide.
Each new vertex lies in no diamond. Hence the type-I maximal
cliques and their sizes, and therefore $S$, are unchanged.
Deleting vertices creates no induced diamond, and no induced
diamond contains a new vertex. By \eqref{eq:pair-family},
$\mathcal P'\subseteq\mathcal P$.
For every $pq\in\mathcal P\setminus A$, the $k+1$ vertices
introduced for $pq$ are common neighbors outside $S$ in $G'$.
Thus $pq\notin A'$ by \eqref{eq:candidates}, giving $A'\subseteq A$.

\paragraph{}
We next verify that $(G',k)$ is reduced. Vertex deletion cannot
enlarge either matching used by Reduction Rules~\ref{rule:add}
and~\ref{rule:delete}. The new vertices add only isolated common
neighbors for old nonedges, and the matching tests for pairs
incident to a new vertex have value zero. Hence neither rule
applies. Reduction Rule~\ref{rule:large} remains inapplicable
because the type-I maximal cliques are unchanged, and every
edge joining their vertices to $S$ that belonged to a type-II
maximal clique still belongs to one. Thus $(G',k)$ is reduced.

By Corollary~\ref{cor:candidates}, there exists a solution $F$
of $(G',k)$ with $F^+\subseteq A'\subseteq A$. Restricting $F$
to $J$ gives an $A$-restricted solution of $(J,k)$.
\end{proof}

We now give the complete proof of Theorem~\ref{thm:main}.

\begin{proof}[Proof of Theorem~\ref{thm:main}]
We describe the algorithm, then verify correctness, the vertex
bound, and polynomial running time.

Given an input $(G,k)$, apply Reduction Rules~\ref{rule:add} and~\ref{rule:delete}
while a rule applies and $k>0$. If $k=0$, return a trivial yes-instance or a trivial no-instance accordingly. Otherwise,
apply Proposition~\ref{prop:preprocess} and fix the resulting
$G,k,S,T$. Compute $\mathcal P$ and perform the size tests in
Lemmas~\ref{lem:pair-bounds} and~\ref{lem:edge-bound}, returning a
trivial no-instance if any test fails. Otherwise compute $A$,
run the marking procedure, and apply Reduction Rule~\ref{rule:mark}
to return $(G',k)$.

The test for $k=0$ decides its instance directly.
The inherited reductions preserve equivalence, and
the size tests reject only no-instances by
Proposition~\ref{prop:preprocess} and
Lemmas~\ref{lem:pair-bounds} and~\ref{lem:edge-bound}.
For an instance that passes these tests,
\eqref{eq:restricted-equivalence} together with
Lemma~\ref{lem:restriction} proves that Reduction Rule~\ref{rule:mark}
returns an equivalent instance of \DFEE{}. No step increases $k$.

By Proposition~\ref{prop:preprocess}, Lemma~\ref{lem:marked-size},
and the size of $\mathcal P$, the output satisfies
\[
 |V(G')|=|V(G)\setminus T|+|R\cap T|
          +(k+1)|\mathcal P\setminus A|
        =O(k^5)+O(k^6)+O(k|\mathcal P|)=O(k^6).
\]
Thus the vertex bound is $O(k^6)$.

All steps run in polynomial time. Maximum matching implements
the forced edits, and the inherited preprocessing is polynomial-time.
The remaining sets are computed by checking pairs and sets of
four vertices, and the marking procedure
is polynomial-time by Lemma~\ref{lem:marked-size}.
The construction also takes polynomial time. Therefore, the kernelization algorithm has polynomial running time.
\end{proof}

\section{Conclusion}\label{sec:conclusion}
We gave a polynomial-time kernel with $O(k^6)$ vertices for
\DFEE{}, improving the $O(k^8)$-vertex bound of Cao et
al.~\cite{CaoRSY22}. By restricting edge additions and
identifying which existing edges contribute additional marked
vertices, we reduce the number of relevant vertex pairs to
$O(k^5)$. A charging argument then bounds the number of
additional marked vertices by $O(k)$ per relevant pair.
These two refinements yield the improvement.
A natural research direction is to establish no-trivial lower bounds for the kernel and narrow the gap between the upper and lower bounds.

\section*{Declaration of generative AI use}
The authors began investigating this problem in June 2026, and did not use generative AI at that time.
During the preparation of this manuscript, the authors only used
OpenAI's ChatGPT (GPT-6.1 Sol) to assist with language polishing, manuscript checking, and the preparation of illustrative TikZ figures.
The authors reviewed and edited the AI-assisted material and
take full responsibility for the content of this manuscript.

\bibliographystyle{alpha}
\bibliography{ref}
\end{document}